\pdfoutput=1
\documentclass[11pt]{article}

\PassOptionsToPackage{dvipsnames,table}{xcolor}
\ifdefined\BLINDREVIEW
  \usepackage[review]{acl}
\else
  \usepackage{acl}
\fi

\usepackage{times}
\usepackage{latexsym}
\usepackage[T1]{fontenc}
\usepackage[utf8]{inputenc}
\usepackage{microtype}
\makeatletter
\IfFileExists{inconsolata.sty}{\usepackage[scaled=0.89]{inconsolata}}{%
  \usepackage{courier}%
  \input{t1pcr.fd}%
  \DeclareFontShape{T1}{pcr}{m}{n}{<->s*[0.84]pcrr8t}{}%
  \DeclareFontShape{T1}{pcr}{b}{n}{<->s*[0.84]pcrb8t}{}%
  \DeclareFontShape{T1}{pcr}{bx}{n}{<->s*[0.84]pcrb8t}{}%
  \DeclareFontShape{T1}{pcr}{m}{sl}{<->s*[0.84]pcrro8t}{}%
  \DeclareFontShape{T1}{pcr}{it}{<->s*[0.84]pcrro8t}{}%
}
\makeatother
\usepackage{booktabs}
\usepackage{graphicx}
\usepackage{amsmath}
\usepackage{amssymb}
\usepackage{multirow}
\usepackage{array}
\usepackage{tabularx}
\usepackage{enumitem}
\usepackage{url}
\usepackage{pifont}
\newcommand{\resourceLink}[3]{%
  \href{#3}{\textcolor{black}{#1\,#2:}~\nolinkurl{#3}}%
}
\newcommand{\hfIcon}{%
  \raisebox{-.37em}[.82em][.18em]{\includegraphics[height=1.43em]{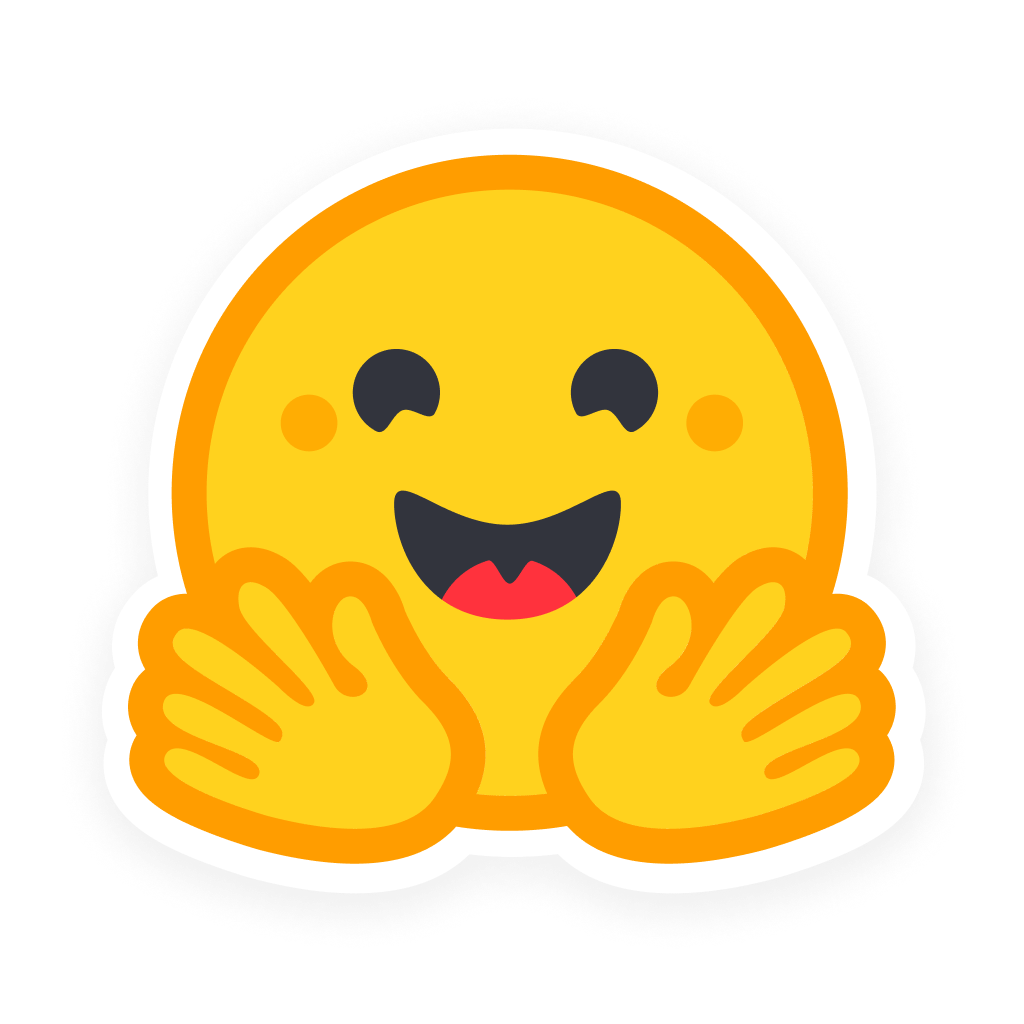}}%
}
\IfFileExists{simpleicons.sty}{%
  \usepackage{simpleicons}%
  \newcommand{\githubIcon}{\raisebox{-.12em}{\simpleicon{github}}}%
}{%
  \newcommand{\githubIcon}{\raisebox{-.15em}{\includegraphics[height=1.05em]{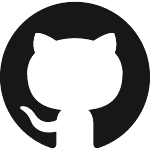}}}%
}
\IfFileExists{stfloats.sty}{\usepackage{stfloats}}{}
\usepackage[most,skins]{tcolorbox}

\definecolor{RowHighlight}{HTML}{EDF3FA}
\definecolor{RowWarm}{HTML}{FCECE8}
\definecolor{CodeBg}{HTML}{F8FAFC}
\definecolor{RuleGray}{HTML}{CBD5E1}
\definecolor{MutedText}{HTML}{64748B}
\definecolor{AccentNavy}{HTML}{1D4E89}

\newcommand{\na}{\textcolor{MutedText}{--}}
\newcommand{\fb}[1]{\textcolor{MutedText}{#1}}

\newcolumntype{L}{>{\raggedright\arraybackslash}X}
\newcolumntype{R}{>{\raggedleft\arraybackslash}X}
\newcolumntype{C}{>{\centering\arraybackslash}X}
\newcolumntype{Y}[1]{>{\hsize=#1\hsize\raggedright\arraybackslash}X}
\newcolumntype{Z}[1]{>{\hsize=#1\hsize\centering\arraybackslash}X}
\newcolumntype{Q}[1]{>{\hsize=#1\hsize\raggedleft\arraybackslash}X}

\newcommand{\tightbooktabs}{%
  \setlength{\aboverulesep}{0pt}%
  \setlength{\belowrulesep}{0pt}%
  \renewcommand{\arraystretch}{1.20}%
}

\definecolor{TraceRedBg}{HTML}{FCECE8}
\definecolor{TraceRedFg}{HTML}{B84A32}
\definecolor{TraceTealBg}{HTML}{E7F4F1}
\definecolor{TraceTealFg}{HTML}{0F766E}
\definecolor{TraceHeadBg}{HTML}{EEF3F9}

\newcommand{\tracefont}{\fontsize{7.8}{9.6}\selectfont\ttfamily}
\newcommand{\traceheadfont}{\fontsize{8.0}{9.8}\selectfont\sffamily\bfseries}
\newcommand{\tracesans}{\fontsize{7.9}{9.8}\selectfont\sffamily}

\tcbset{
  tracebox/.style={
    enhanced,
    colback=white,
    colframe=black!16,
    boxrule=0.48pt,
    arc=3.5pt,
    outer arc=3.5pt,
    left=5pt,
    right=5pt,
    top=4.5pt,
    bottom=4.5pt,
    before skip=1pt,
    after skip=2pt,
  }
}


\newcommand{\tok}[1]{\texttt{#1}}

\newcommand{\MethodSFT}{\textsc{PLC-SFT}}
\newcommand{\MethodRL}{\textsc{PLC-RL}}
\newcommand{\MethodOPD}{\textsc{PLC-OPD}}
\newcommand{\MethodRLOPD}{\textsc{PLC-RL-OPD}}
\newcommand{\StratumOne}{\textsc{Stratum~I}}
\newcommand{\StratumTwo}{\textsc{Stratum~II}}

\title{Beyond Modular Composition: Entry Binding and Cross-Stratum\\Transfer in Cyclic Control Code Generation}

\author{
  Wei Zhang\textsuperscript{\rm 1},
  {\bf Jian Yang}\textsuperscript{\rm 1}\thanks{Corresponding Author.},
  {\bf Mu Li}\textsuperscript{\rm 1},
  {\bf Yuanbo Wang}\textsuperscript{\rm 1},
  {\bf Bing Wang}\textsuperscript{\rm 1}, \\
  {\bf Aishan Liu}\textsuperscript{\rm 1},
  {\bf Xianglong Liu}\textsuperscript{\rm 1},
  {\bf Libo Qin}\textsuperscript{\rm 2},
  {\bf Yihang Lou}\textsuperscript{\rm 3},
  {\bf Yan Bai}\textsuperscript{\rm 3} \\
  \textsuperscript{\rm 1}SKLCCSE, Beihang University;
  \textsuperscript{\rm 2}Harbin Institute of Technology (Shenzhen);
  \textsuperscript{\rm 3}Peking University \\
  \texttt{\{zwpride,jiayang\}@buaa.edu.cn} \\
  \resourceLink{\hfIcon}{HF}{https://huggingface.co/collections/Multilingual-Multimodal-NLP/plc-bench} \\
  \resourceLink{\githubIcon}{GitHub}{https://github.com/CSJianYang/Industrial-Coder}
}
\begin{document}
\maketitle

\begin{abstract}
We evaluate 29 generation configurations on 1,150 Chinese-language Structured Text tasks with 743,687 scheduled scans at simulated 10\,ms intervals. Every prompt requests a function block named \texttt{DUT}. We score each prediction with the specified caller and with a caller that can bind to a single eligible block under another name. On 150 coordination and recovery tasks, binding raises \textsc{Kimi-K2.7-Code}'s mean task score from 0.7\% to 74.0\%. In a single-seed \textsc{Qwen2.5-7B-Instruct} study, we compare three 128-update branches from \MethodSFT{}. Under entry binding, the execution-reward branch \MethodRL{} scores 91.0\% versus 66.8\% for \MethodSFT{} on 987 held-out composition tasks and 13 foundational tasks combined. On coordination and recovery, their scores are 2.8\% and 2.7\%, respectively (paired family bootstrap difference $+0.17$ percentage points, 95\% interval $[-0.73, +1.05]$). Across four adapted checkpoints, 405 of 600 outputs on this stratum yield no executable. Of 195 executables, 194 fail at least one scenario and 143 disagree on the first scan of some scenario. Pooling by task count ranks \MethodRL{} above \textsc{Qwen3.8-27B} (79.5\% vs.\ 77.5\%), reversing their coordination and recovery ranking (2.8\% vs.\ 82.6\%).
\end{abstract}

\section{Introduction}
\label{sec:intro}

\begin{figure}[t]
  \centering
  \includegraphics[width=\columnwidth]{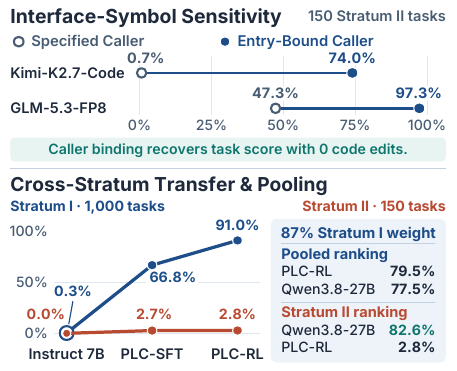}
  \caption{Two evaluation sensitivities in cyclic control benchmarks. Top: entry-bound invocation recovers task score over the specified \tok{DUT} caller on 150 \StratumTwo{} tasks with zero code edits. Bottom: single-seed 7B updates reach 91.0\% on \StratumOne{} versus 2.8\% on \StratumTwo{}, yet 87.0\% task-count pooling ranks \MethodRL{} above \textsc{Qwen3.8-27B}.}
  \label{fig:teaser}
\end{figure}

Programmable logic controllers govern industrial automation and safety interlocks via IEC~61131-3 Structured Text blocks that update outputs and internal state across periodic scan loops~\citep{iec61131_3_2013}. Recent PLC benchmarks advance beyond static syntax gates toward iterative verifier-assisted synthesis~\citep{llm4plc2024}, scan-by-scan POU interface and execution replay~\citep{cyclebench2026}, and closed-loop virtual plant simulation~\citep{plcworld2026}. Yet single-pass evaluation across heterogeneous models and adapted checkpoints leaves three measurement questions open: how much score is lost solely when a model emits a different block identifier instead of a requested identifier, whether two-primitive composition training transfers to multi-rule coordination and recovery, and how stratum weights shift pooled rankings~\citep{evalplus2023}.

We pair a dual-contract, two-stratum cyclic benchmark with a controlled single-seed post-training study (Figure~\ref{fig:teaser}). All 1,150 Chinese-language prompts explicitly request \tok{FUNCTION\_BLOCK DUT}; across a benchmark totaling 743,687 scheduled simulated 10\,ms scans, we score one prediction per task and configuration under both the specified \tok{DUT} caller (\emph{Strict}) and an \emph{Entry-Bound} caller binding to a sole eligible declared block without editing code or assertions (introduced retrospectively on \StratumOne{} and pre-specified before collecting \StratumTwo{} predictions). We organize tasks into \StratumOne{} (13 retained foundational tasks plus 987 parallel two-primitive compositions from 55 held-out unordered pairs across 20 primitives, checked against 1,000 negative controls) and \StratumTwo{} (150 coordination and recovery tasks across 15 archetypes, checked against 520 behavioral mutants). From a 9,003-example full-parameter checkpoint \MethodSFT{} on Qwen2.5-7B-Instruct~\citep{qwen25technical2024}, we compare three single-seed 128-update branches over identical student prompts: execution-reward policy optimization \MethodRL{}~\citep{deepseekmath2024}, privileged-reference self-distillation \MethodOPD{}~\citep{opsd2026}, and \MethodRLOPD{}. Across 33,350 evaluations over 29 configurations, caller binding lifts \textsc{Kimi-K2.7-Code} from 0.7\% to 74.0\% and hosted \textsc{GLM-5.3-FP8} from 47.3\% to 97.3\% on \StratumTwo{}, whereas 128 updates lift \MethodRL{} from 66.8\% to 91.0\% on \StratumOne{} while \StratumTwo{} stays at 2.8\% ($+0.17$\,pp vs.\ \MethodSFT{}), with 405/600 adapted 7B outputs yielding no executable and 194/195 executables failing at least one scenario.

Our contributions are threefold:
\begin{enumerate}[leftmargin=13pt, itemsep=1.2pt, topsep=2.0pt]
  \item We measure how much task score is recovered by changing only caller binding across 33,350 fixed predictions (1,150 tasks, 743,687 scheduled simulated 10\,ms scans), reporting block names, compilation, and full passes separately.
  \item From a shared \textsc{Qwen2.5-7B-Instruct} supervised checkpoint, three single-seed branches see identical student prompts over 128 updates, reaching 84.1\%--91.0\% on \StratumOne{} while remaining at 1.3\%--3.6\% on \StratumTwo{}.
  \item Among 194 compiled \StratumTwo{} outputs failing at least one scenario across the four adapted 7B checkpoints, 143 already disagree with the oracle on scan~0; we also derive the $\approx 84.9\%$ mixture crossover between \MethodRL{} and \textsc{Qwen3.8-27B}.
\end{enumerate}

\section{Cyclic Benchmark and Framework}
\label{sec:method}

\begin{figure*}[t]
  \centering
  \includegraphics[width=\textwidth]{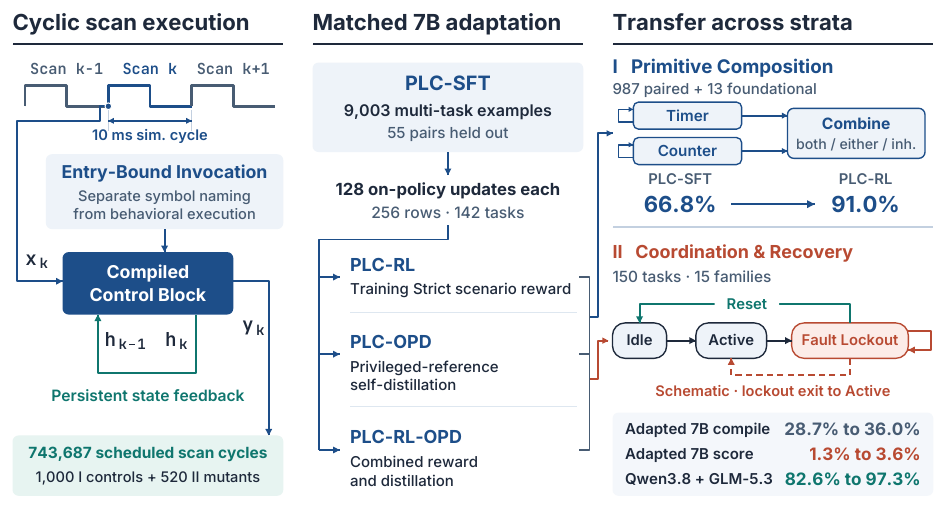}
  \caption{Simulated 10\,ms cyclic verification and dual-stratum 7B adaptation framework. Left: compiled blocks update outputs and internal state $h_{k-1}$ across scans under specified or entry-bound callers. Center and Right: single-seed 128-update branches from \MethodSFT{} reach 91.0\% overall on \StratumOne{} (92.0\% on the 987 parallel two-primitive compositions), while remaining at 1.3\%--3.6\% on coordination and recovery (\StratumTwo{}).}
  \label{fig:framework}
\end{figure*}

\subsection{Cyclic Execution and Entry Binding}
\label{sec:contract}
A Structured Text function block defines a discrete-time transducer $(y_{ijk}, h_{ijk}) = F_i(x_{ijk}, h_{ij,k-1}; t_k)$ at simulated ticks $t_k = 10k\,\text{ms}$ for zero-based scans $k \in \{0,\dots,T_{ij}-1\}$ from per-scenario initial state $h_{ij,-1}$ (Figure~\ref{fig:framework}). We collect one scored answer per task and configuration in Chinese with typed I/O declarations and an explicit request for \tok{FUNCTION\_BLOCK DUT} (twice in \StratumOne{}, once in \StratumTwo{}), with no correctness retries. The harness extracts Structured Text (taking a sole fenced block or stripping outer fences), applies a conservative static source gate, checks public I/O types, and strips \tok{//} comments outside strings before attempting MatIEC C99 translation and GCC compilation ($B_i^c$). With $R_{ij}^c$ denoting clean scenario exit and complete output shape, task score averages scenario passes:
\begin{equation}
\begin{aligned}
  S_i^c &= \frac{100}{m_i} \sum_{j=1}^{m_i} \mathbf{1}\Big[B_i^c \land R_{ij}^c\\[-3pt]
  &\hspace{1.8em}\land \forall k,d,\; \mathrm{match}_i(y_{ijkd}^c, y_{ijkd}^{\star})\Big],
\end{aligned}
  \label{eq:task_score}
\end{equation}
where $\mathrm{match}_i$ requires finite outputs with zero tolerance on discrete \tok{BOOL/INT/DINT} fields, $10^{-4}$ absolute tolerance on \tok{REAL} fields in the 13 retained \StratumOne{} tasks, and $10^{-4} + 2\times 10^{-5}|y_{ijkd}^{\star}|$ for \tok{REAL} fields across the 987 synthesized \StratumOne{} tasks (\StratumTwo{} is purely discrete). \emph{Strict} ($c=\text{strict}$) links a fixed \tok{DUT} caller; \emph{Entry-Bound} ($c=\text{bound}$) masks comments/strings to find block names case-insensitively and rebinds caller symbols when a single block passes source and I/O checks (falling back to Strict otherwise), keeping candidate code and assertions identical.

\begin{table}[t]
\centering
\fontsize{7.9}{9.4}\selectfont
{\tightbooktabs
\setlength{\tabcolsep}{4.3pt}
\begin{tabularx}{\columnwidth}{L r r}
\toprule
\textbf{Benchmark Dimension} & \textbf{\StratumOne{}} & \textbf{\StratumTwo{}} \\
\midrule
Control regime & Modular pairs & Coord.\ \& recov. \\
Unique evaluation tasks & 1,000 & 150 \\
Structural organization & 20 primitives & 15 families \\
Held-out structure & 55 pairs + 13 ret. & 150 specs \\
Execution scenarios & 7,346 & 1,100 \\
Scheduled 10\,ms scan cycles & 463,147 & 280,540 \\
Dual-oracle reference pass & 1,000 / 1,000 & 150 / 150 \\
Neg.\ controls / mutants caught & 1,000 / 1,000 & 520 / 520 \\
\rowcolor{RowHighlight}
Boundary anchor scope & 20 primitives & 390 anchors \\
\bottomrule
\end{tabularx}}
\caption{Summary of the two cyclic evaluation strata across 1,150 tasks and 743,687 scheduled simulated 10\,ms scans.}
\label{tab:strata}
\end{table}

\subsection{Two-Stratum Benchmark Construction}
\label{sec:strata}
Table~\ref{tab:strata} contrasts the two strata. Both exhibit input-history dependence: identical zero-based scan indices and public input vectors map to distinct oracle outputs in at least 942/1,000 \StratumOne{} tasks (931 synthetic, 11 retained) and 150/150 \StratumTwo{} tasks. They differ in coupling structure. \StratumOne{} spans 1,000 tasks, 7,346 scenarios (2--100 scans, mean 63.0), and 463,147 scheduled scans: 13 inherited foundational tasks plus 987 compositions across 329 topologies from 55 held-out unordered pairs ($54\times 18 + 1\times 15$). Each synthesized task updates two primitives from a 20-primitive library independently in parallel before a combinational rule (\tok{both}, \tok{either}, \tok{inhibit}), and all 1,000 \StratumOne{} tasks pass a Python oracle while rejecting 1,000 compile-valid negative controls (one per task). \StratumTwo{} spans 150 coordination, queuing, staging, and recovery tasks across 15 archetypes (10 variants each), 1,100 scenarios (2--12,024 scans, mean 255.0), and 280,540 scheduled scans, enforcing 6--9 scenarios per task with at least one $256+$-scan trace (minimum max length 360; 290 traces $\ge 256$), explicit \tok{Reset} rules, 390 boundary anchors, and 520 rejected behavioral mutants.

\subsection{Execution-Reward Policy Optimization}
\label{sec:rl}
We fine-tune all 7.62B parameters of Qwen2.5-7B-Instruct~\citep{qwen25technical2024} on 9,003 multi-task examples disjoint from the 55 held-out pairs and \StratumTwo{} to obtain \MethodSFT{}. From \MethodSFT{}, \MethodRL{} runs 128 updates across a frozen 256-row pool (142 tasks across 87 pairs) via two shuffled passes sharing the exact prompt sequence across arms (512 exposures, 2,048 rollouts). Sampling $G=4$ completions $\{y_1,\dots,y_G\}$ per prompt, Strict training replay yields $r_g = S_g^{\text{strict}}/100 \in [0, 1]$ and advantages $A_g = (r_g - \bar{r}) / (s_r + 10^{-4})$ (sample std $s_r$ over $G-1$) under clipped token-level GRPO~\citep{deepseekmath2024} with $\beta = 0.01$ toward \MethodSFT{} $\pi_{\mathrm{ref}}$:
\begin{equation}
\begin{aligned}
  \mathcal{J}_{\mathrm{GRPO}}(\theta) &= \mathbb{E}\bigg[\frac{1}{G}\sum_{g=1}^{G}\frac{1}{|y_g|}\sum_{t=1}^{|y_g|}\Big( \min\!\big(\rho_{g,t}\widetilde{A}_{g,t},\\[-2pt]
  &\hspace{0.7em}\mathrm{clip}(\rho_{g,t}, 1-\epsilon, 1+\epsilon)\widetilde{A}_{g,t}\big)\\[-2pt]
  &\hspace{0.7em}- \beta K_{g,t}\Big)\bigg],
\end{aligned}
  \label{eq:grpo}
\end{equation}
with $\rho_{g,t} = \pi_\theta(y_{g,t}\mid x, y_{g,<t}) / \pi_{\mathrm{old}}(y_{g,t}\mid x, y_{g,<t})$, $\epsilon = 0.2$, $\widetilde{A}_{g,t} = A_g$, $u_{g,t} = \mathrm{clip}(\log\pi_{\mathrm{ref}} - \log\pi_\theta, -20, 20)$, and $K_{g,t} = \mathrm{clip}(\exp(u_{g,t}) - u_{g,t} - 1, -10, 10)$.

\subsection{Privileged-Reference Self-Distillation}
\label{sec:opd}
We also evaluate privileged-reference on-policy self-distillation~\citep{opsd2026,rethinkingopsd2026} over the exact same 128 batches and rollout budget. The rollout policy $\pi_{\mathrm{old}}$ re-scores sampled completion tokens $y_{g,t}$ gradient-free under an augmented prompt $x^{+}$ carrying guidance and an execution-verified reference (128 gold rows plus 128 rows cycled from 18 pre-validated \textsc{GLM-5.3} solutions), giving a detached completion-masked margin $d_{g,t}$:
\begin{equation}
\begin{aligned}
  d_{g,t} &= \log \pi_{\mathrm{old}}(y_{g,t} \mid x^{+}, y_{g,<t})\\[-2pt]
          &\quad - \log \pi_{\mathrm{old}}(y_{g,t} \mid x, y_{g,<t}),\\
  \widetilde{A}_{g,t} &= A_g + \lambda d_{g,t}.
\end{aligned}
  \label{eq:opd}
\end{equation}
Setting $A_g = 0, \lambda = 0.1$ defines \MethodOPD{} (no online reward calls, pre-validated references), while retaining $A_g$ at $\lambda = 0.1$ defines \MethodRLOPD{}, comparing three fixed 128-update recipes from \MethodSFT{}.

\section{Experiments}
\label{sec:experiments}

\begin{table*}[t]
\centering
\fontsize{7.9}{9.5}\selectfont
{\tightbooktabs
\setlength{\tabcolsep}{5.2pt}
\begin{tabularx}{\textwidth}{L r r r r r r r r}
\toprule
& \multicolumn{2}{c}{\textbf{\StratumOne{}: Composition, \%}} & \multicolumn{5}{c}{\textbf{\StratumTwo{}: Coordination \& Recovery}} & \textbf{All} \\
\cmidrule(lr){2-3} \cmidrule(lr){4-8} \cmidrule(l){9-9}
\textbf{Model / Configuration} & \textbf{Strict} & \textbf{Bound} & \textbf{Strict} & \textbf{Bound} & \textbf{Cmp., \%} & \textbf{Cond., \%} & \textbf{Full /150} & \textbf{Pool, \%} \\
\midrule
\multicolumn{9}{l}{\textit{Frontier Hosted Configurations}} \\
\textsc{GLM-5.3-FP8}             & 98.3 & 98.3 & 47.3 & \textbf{97.3} & \textbf{97.3} & \textbf{100.0} & \textbf{146} & 98.2 \\
\textsc{DeepSeek-V4.1-Flash}     & \textbf{99.8} & \textbf{99.8} & \textbf{80.6} & 95.2 & 95.3 & 99.9 & 142 & \textbf{99.2} \\
\textsc{GLM-5.3-FP16}            & 85.3 & 85.3 & 60.7 & 92.7 & 92.7 & \textbf{100.0} & 139 & 86.3 \\
\textsc{Kimi-K2.7-Code}          & 16.2 & 93.0 &  0.7 & 74.0 & 76.7 & 96.5 & 108 & 90.5 \\
\midrule
\multicolumn{9}{l}{\textit{Local Open-Weight Configurations, 4B to 70B}} \\
\rowcolor{RowHighlight}
\textsc{Qwen3.8-27B}             & 76.8 & 76.8 & \textbf{82.6} & \textbf{82.6} & \textbf{84.0} & \textbf{98.3} & \textbf{122} & 77.5 \\
\textsc{gpt-oss-20B}             & 70.0 & 70.0 & 46.9 & 47.5 & 52.0 & 91.4 &  63 & 67.1 \\
\textsc{Qwen3.6-27B}             & 82.8 & 82.8 & 40.9 & 40.9 & 42.0 & 97.3 &  59 & 77.4 \\
\textsc{Qwen3.6-35B-A3B}         & 58.0 & 62.5 & 28.6 & 38.4 & 45.3 & 84.8 &  48 & 59.3 \\
\textsc{Gemma-4-26B-A4B}         & \textbf{83.2} & 86.1 &  2.7 & 38.1 & 42.0 & 90.8 &  50 & 79.9 \\
\textsc{Gemma-4-31B}             &  0.5 & \textbf{95.7} &  0.0 & 32.0 & 36.7 & 87.3 &  45 & \textbf{87.4} \\
\textsc{Qwen3-Coder-30B-A3B}     & 23.2 & 23.2 & 29.3 & 29.3 & 54.7 & 53.6 &  23 & 24.0 \\
\textsc{Llama-3.1-70B-Instruct}  & 11.3 & 11.3 & 24.9 & 24.9 & 54.0 & 46.1 &  16 & 13.1 \\
\textsc{Qwen3.5-9B-FP8KV}        & 12.8 & 12.8 &  9.1 &  9.1 & 18.0 & 50.6 &   8 & 12.3 \\
\midrule
\multicolumn{9}{l}{\textit{Single-Seed Full-Parameter 7B Suite}} \\
\fb{\textsc{Qwen2.5-7B-Instruct}} & \fb{0.3} & \fb{0.3} & \fb{0.0} & \fb{0.0} & \fb{2.0} & \fb{0.0} & \fb{0} & \fb{0.2} \\
\MethodSFT{}                     & 66.8 & 66.8 &  2.7 &  2.7 & 28.7 &  9.3 &   0 & 58.4 \\
\MethodOPD{}                     & 84.1 & 84.1 &  1.3 &  1.3 & \textbf{36.0} &  3.7 &   0 & 73.3 \\
\rowcolor{RowHighlight}
\MethodRLOPD{}                   & 86.2 & 86.2 & \textbf{3.6} & \textbf{3.6} & 33.3 & \textbf{10.8} & \textbf{1} & 75.5 \\
\rowcolor{RowHighlight}
\MethodRL{}                      & \textbf{91.0} & \textbf{91.0} &  2.8 &  2.8 & 32.0 &  8.9 &   0 & \textbf{79.5} \\
\bottomrule
\end{tabularx}}
\caption{Main results across hosted, local open-weight, and single-seed 7B configurations on \StratumOne{} (1,000 tasks) and \StratumTwo{} (150 tasks). Strict and Bound score fixed predictions under specified \tok{DUT} versus entry-bound callers; \StratumTwo{} Bound compile rate (Cmp., \%), conditional score (Cond., \%), full passes (Full /150), and 1,150-task pooled score (Pool, \%) are shown. Boldface marks within-tier maxima; all 29 rows appear in Appendix~\ref{app:leaderboard}.}
\label{tab:main_results}
\end{table*}

\subsection{Experimental Setup}
\label{sec:setup}
We evaluate 29 model, post-training, and serving configurations across all 1,150 tasks, totaling 33,350 configuration-task pairs and 21.6 million scheduled scan positions per contract, with complete serving records and 29-row ledgers in Appendices~\ref{app:leaderboard} and~\ref{app:runtime}. The cross-model suite spans four hosted API routes—including two distinct \textsc{GLM-5.3} routes labeled by nominal serving precision as \textsc{GLM-5.3-FP8} (direct SGLang route) and \textsc{GLM-5.3-FP16} (passthrough gateway route), whose upstream server weights are not independently verified—and 20 local open-weight SGLang configurations from 4B to 70B parameters across dense and MoE backbones~\citep{yang2025qwen3,deepseek2025r1}, including a BF16 versus FP8 KV-cache comparison under identical BF16 weights on \textsc{Qwen3.5-9B}. For the five local 7B Transformers runs, we initialize from Qwen2.5-7B-Instruct~\citep{qwen25technical2024} and update all 7.62B parameters in bfloat16 using ms-swift~\citep{swift2024}: \MethodSFT{} trains for 144 steps at learning rate $10^{-5}$ on 9,003 multi-task examples across 20 primitives (997 group-disjoint validation examples; 55 test pairs held out), and \MethodRL{}, \MethodOPD{}, and \MethodRLOPD{} run 128 updates at learning rate $5\times 10^{-7}$ across the shared 256-row pool spanning 142 tasks ($G=4$, 8,192-token generation cap, $\beta=0.01$), evaluated at step 128 with clarified compilation instructions.

\subsection{Caller Binding and Leaderboard}
\label{sec:leaderboard}
Table~\ref{tab:main_results} compares specified \tok{DUT} caller scores against entry-bound scores on the identical predictions. Although every prompt explicitly requests \tok{FUNCTION\_BLOCK DUT}, several high-scoring generators emit alternative block names: rebinding only the caller lifts \textsc{GLM-5.3-FP8} from 47.3\% to 97.3\% on \StratumTwo{} (146/150 full passes), \textsc{DeepSeek-V4.1-Flash} from 80.6\% to 95.2\%, and \textsc{GLM-5.3-FP16} from 60.7\% to 92.7\%. Larger recoveries appear on \textsc{Kimi-K2.7-Code}, rising from 16.2\% to 93.0\% on \StratumOne{} and from 0.7\% to 74.0\% on \StratumTwo{}, and on \textsc{Gemma-4-31B}, rising from 0.5\% to 95.7\% on \StratumOne{} and from 0.0\% to 32.0\% on \StratumTwo{}. The four hosted frontier routes achieve 96.5\% to 100.0\% conditional task score on their compiled \StratumTwo{} subsets, while among local open-weight configurations \textsc{Qwen3.8-27B} reaches 82.6\% task score (122/150 full passes, 98.3\% conditional score) with zero difference between Strict and Bound.

\begin{table}[t]
\centering
\fontsize{7.8}{9.4}\selectfont
{\tightbooktabs
\setlength{\tabcolsep}{3.3pt}
\begin{tabularx}{\columnwidth}{L r r r r r}
\toprule
& \multicolumn{2}{c}{\textbf{\StratumOne{}}} & \multicolumn{3}{c}{\textbf{\StratumTwo{}: Coord.}} \\
\cmidrule(lr){2-3} \cmidrule(l){4-6}
\textbf{7B Variant} & \textbf{Syn.} & \textbf{Ret.} & \textbf{Bnd.} & \textbf{$\Delta$ CI, pp} & \textbf{W/T/L} \\
\midrule
\fb{\textsc{Instruct-7B}} & \fb{0.2}  & \fb{7.7}      & \fb{0.0}     & \fb{Untuned}    & \fb{Untuned} \\
\MethodSFT{}          & 67.3      & \textbf{28.7} & 2.7          & \text{Baseline} & \text{Ref.} \\
\MethodOPD{}          & 85.0      & 20.9          & 1.3          & $[-3.3,\,+0.1]$ & 1/9/5 \\
\rowcolor{RowHighlight}
\MethodRLOPD{}        & 87.2      & 11.4          & \textbf{3.6} & $[-1.1,\,+3.2]$ & 5/6/4 \\
\rowcolor{RowHighlight}
\MethodRL{}           & \textbf{92.0} & 11.0      & 2.8          & $[-0.7,\,+1.0]$ & 5/6/4 \\
\bottomrule
\end{tabularx}}
\caption{Single-seed 7B entry-bound mean task scores (\%) splitting \StratumOne{} into 987 tasks from 55 held-out pairs (Syn.) and 13 retained tasks (Ret.), alongside \StratumTwo{} mean score, 15-family paired bootstrap 95\% CIs on mean difference $\Delta$ versus \MethodSFT{} (pp), and family W/T/L (\MethodOPD{}: 1 win, 9 zero-ties, 5 losses).}
\label{tab:ablation}
\end{table}

\begin{figure}[t]
\centering
\begin{tcolorbox}[tracebox]
{\traceheadfont Two Verified \StratumTwo{} Failures}\\[2.2pt]
\colorbox{CodeBg}{\parbox{\dimexpr\linewidth-6pt\relax}{\tracefont
\textcolor{AccentNavy}{// PLC-RL, v16\_airlock\_sequence\_00 (excerpt)}\\
CASE Stage OF 0: IF OuterClosed AND InnerClosed THEN Stage:=1;\\
END\_IF; ... END\_CASE; END\_IF; END\_IF; \textcolor{TraceRedFg}{Stage:=0; Age:=0; ...}\\[1.5pt]
\textcolor{AccentNavy}{// PLC-OPD, v16\_bounded\_retry\_04 (excerpt)}\\
4: IF Reset OR Abort THEN State:=0; Age:=0; Attempts:=0;\\
\hspace*{0.8em}\textcolor{TraceRedFg}{ELSE State:=1; Age:=0; Attempts:=1;} END\_IF;}}
\vspace{2.2pt}

{\tracesans
\renewcommand{\arraystretch}{1.12}
\begin{tabularx}{\linewidth}{@{}lL@{}}
\textbf{\textcolor{TraceRedFg}{\MethodRL{}}} & In \tok{complete\_both\_directions}, trailing assignments zero \tok{Stage/UnlockOuter} at scan~0 ($0/0$ vs.\ oracle $1/1$).\\
\textbf{\textcolor{TraceRedFg}{\MethodOPD{}}} & Passes 4/7 task scenarios; in \tok{all\_retries\_exhausted}, leaves \tok{State=4} for $1$ at scan~29 with \tok{Reset=Abort=0}.\\
\textbf{\textcolor{TraceTealFg}{\textsc{Qwen3.8-27B}}} & Passes all scenarios on both \tok{v16\_airlock\_sequence\_00} and \tok{v16\_bounded\_retry\_04}.\\
\end{tabularx}}
\end{tcolorbox}
\caption{Verified post-compilation trace excerpts on \StratumTwo{} illustrating scan-end state overwrite (\MethodRL{}, \tok{v16\_airlock\_sequence\_00}) and premature lockout exit (\MethodOPD{}, \tok{v16\_bounded\_retry\_04}).}
\label{fig:forensic_trace}
\end{figure}

\subsection{Single-Seed 7B Adaptation Ablation}
\label{sec:ablation}
Tables~\ref{tab:main_results} and~\ref{tab:ablation} report our single-seed 7B suite. Untuned \textsc{Qwen2.5-7B-Instruct} yields only 15 executables on \StratumOne{} (0.2\% across the 987 held-out pair tasks; 7.7\% on the 13 retained tasks via a full pass on \tok{plc\_eval\_heater}, pooling to 0.3\%) and 3 zero-score executables on \StratumTwo{}. \MethodSFT{} lifts \StratumOne{} to 66.8\% (67.3\% Syn., 28.7\% Ret.), and 128 updates reach 91.0\% (\MethodRL{}, 92.0\% Syn.), 84.1\% (\MethodOPD{}, 85.0\% Syn.), and 86.2\% (\MethodRLOPD{}, 87.2\% Syn.). By contrast, \StratumTwo{} scores remain within 1.3\% to 3.6\%, with all 15-family mean-difference 95\% CIs versus \MethodSFT{} spanning zero; \MethodOPD{} improves one family, ties nine at zero, and declines on five despite raising compilation from 28.7\% to 36.0\%. All 600 \StratumTwo{} outputs from the four adapted 7B arms contain a single \tok{DUT} header (including all 107 length-limited responses), so caller binding leaves their scores unchanged: 405 (67.5\%) yield no executable and 194 of 195 executables (99.5\%) fail at least one scenario (1 full pass on \tok{v16\_pump\_failover\_02} by \MethodRLOPD{}; Figure~\ref{fig:forensic_trace}).

\section{Analysis}
\label{sec:analysis}

\begin{figure}[t]
  \centering
  \includegraphics[width=\columnwidth]{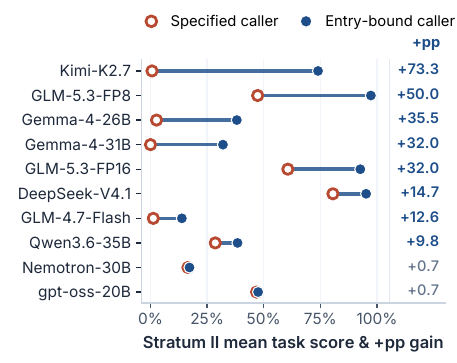}
  \caption{Specified \tok{DUT} versus entry-bound mean task score across the ten configurations with positive \StratumTwo{} binding gains (0/29 negative).}
  \label{fig:entry_decoupling}
\end{figure}

\subsection{Caller Binding Across Configurations}
\label{sec:ana_entry}
Across all 33,350 pairs, entry binding never lowers a task score, yielding positive gains on 5/29 configurations in \StratumOne{} and 10/29 in \StratumTwo{} (Figure~\ref{fig:entry_decoupling}). Overall, 22,326/29,000 \StratumOne{} and 3,001/4,350 \StratumTwo{} outputs declare a sole \tok{DUT}, whereas 2,872 and 783 declare a sole other name; rebinding lifts executables from 12,731 to 14,872 on \StratumOne{} (+1,898 full passes) and from 1,172 to 1,611 on \StratumTwo{} (+367 full passes). On \StratumTwo{}, \textsc{Kimi-K2.7-Code} uses \tok{DUT} on 2/150 tasks (\tok{v16\_arbiter\_05}, \tok{v16\_batch\_lid\_03}) and other names on 148 ($+73.3$\,pp, +113 executables, +107 full passes), \textsc{GLM-5.3-FP8} (73 sole \tok{DUT}) and \textsc{GLM-5.3-FP16} (92) gain $+50.0$ and $+32.0$\,pp, and \textsc{Gemma-4-26B-A4B}, \textsc{Gemma-4-31B}, and \textsc{GLM-4.7-Flash} gain $+35.5$, $+32.0$, and $+12.6$\,pp (Appendix~\ref{app:prompt_binding}).

\begin{figure}[t]
  \centering
  \includegraphics[width=\columnwidth]{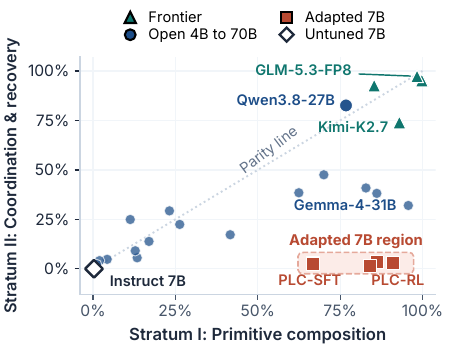}
  \caption{Entry-bound task-score plane across all 29 configurations with an illustrative region marking the four adapted 7B checkpoints.}
  \label{fig:stratum_chasm}
\end{figure}

\subsection{Two-Stratum Score Distribution}
\label{sec:ana_chasm}
Figure~\ref{fig:stratum_chasm} maps all 29 configurations across both strata. Hosted routes \textsc{GLM-5.3-FP8} and \textsc{DeepSeek-V4.1-Flash} reach 95.2\%--99.8\% on both strata, and \textsc{Qwen3.8-27B} (X-High thinking, 64\,Ki cap, 3.21M \StratumTwo{} output tokens vs.\ 0.27M for \MethodRL{} at 8\,Ki direct) scores 82.6\% on \StratumTwo{} and 76.8\% on \StratumOne{}. By contrast, the four adapted 7B arms span 66.8\%--91.0\% on \StratumOne{} versus 1.3\%--3.6\% on \StratumTwo{}, and mid-tier \textsc{Gemma-4-31B} (95.7\% vs.\ 32.0\%) and \textsc{Gemma-4-26B-A4B} (86.1\% vs.\ 38.1\%) also drop sharply. Both strata require input-history tracking ($\ge 942/1{,}000$ vs.\ $150/150$ witness tasks), and they also differ in task coupling, authoring process, and trace length alongside model serving budgets, so this contrast does not isolate memory demands.

\begin{figure}[t]
  \centering
  \includegraphics[width=\columnwidth]{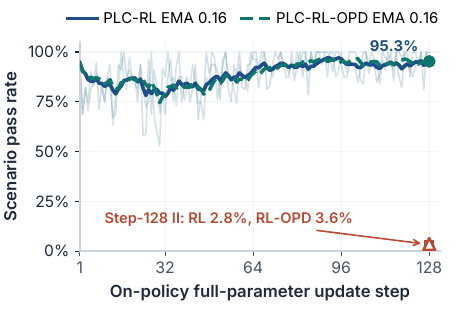}
  \caption{Strict training rollout pass rates (raw and EMA $\alpha=0.16$) across 128 updates versus step-128 \StratumTwo{} endpoints.}
  \label{fig:training_dynamics}
\end{figure}

\subsection{On-Policy Rollout Saturation}
\label{sec:ana_dynamics}
Figure~\ref{fig:training_dynamics} tracks training rollout pass rates over 128 updates alongside step-128 \StratumTwo{} scores. Raw pass rates for \MethodRL{} and \MethodRLOPD{} average 81.2\% and 83.0\% over steps 1--16 and reach 94.6\% and 95.6\% over steps 113--128 (final EMA 95.3\% for both), with 67.6\% (346/512) of 4-rollout groups in each branch having zero reward variance. Step completion lengths average 331.3, 335.4, and 335.1 tokens across \MethodRL{}, \MethodOPD{}, and \MethodRLOPD{} (max step mean 858.9; mean logged reference KL 0.0012--0.0031), achieving high late-training reward on the repeated prompt pool while step-128 \StratumTwo{} scores remain at 2.8\%, 1.3\%, and 3.6\%.

\begin{figure}[t]
  \centering
  \includegraphics[width=\columnwidth]{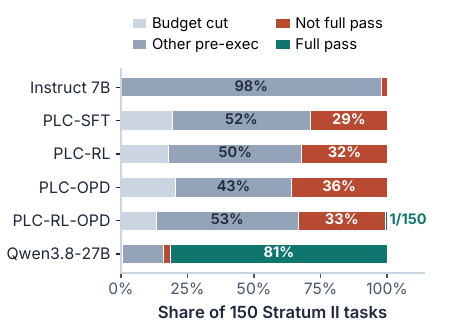}
  \caption{Disjoint outcome breakdown across 150 \StratumTwo{} tasks: budget hits, pre-execution failures, non-full-pass executables, and full passes.}
  \label{fig:failure_partition}
\end{figure}

\subsection{Pre-Execution Gates and First-Fault Scan}
\label{sec:ana_partition}
Figure~\ref{fig:failure_partition} splits \StratumTwo{} into four disjoint outcomes. Untuned \textsc{Qwen2.5-7B-Instruct} fails pre-execution on 147/150 tasks (114 interface, 3 source-gate, 30 ST compile errors). Across the 600 adapted 7B outputs, 405 (67.5\%) yield no executable—107 budget hits (13.3\%--20.7\%) and 298 non-truncated ST compile errors (43.3\%--53.3\%). Of the 195 executables, 131 score zero, 63 pass partially, and 1 passes all scenarios (\MethodRLOPD{}). Short traces already expose all 194 failing adapted-7B executables: 143 (73.7\%) disagree on scan~0, 192 within scans 0--7, and all 194 on a $\le 64$-scan scenario (4 FIFO binaries hit 11 bounds exits). Of 406 adapted-7B runs scheduled for $\ge 64$ scans, 402 return normally: 232, 99, 82, and 78 match for the first 1, 8, 32, and 64 scans (158 through scan~1), and 71 throughout. Suite-wide, 41/588 non-full-pass \StratumTwo{} executables across 15 configurations pass all $\le 64$-scan traces yet fail on $>64$-scan traces (27 first failing at $k\ge 64$).

\begin{figure}[t]
  \centering
  \includegraphics[width=\columnwidth]{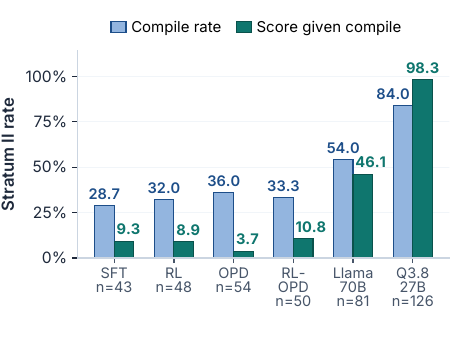}
  \caption{Compilation rate and conditional score given compilation ($n$ compiled shown) on \StratumTwo{}.}
  \label{fig:compiled_precision}
\end{figure}

\subsection{Compilation and Conditional Task Score}
\label{sec:ana_precision}
Figure~\ref{fig:compiled_precision} compares \StratumTwo{} compile rates and conditional scores on each compiled subset. \MethodOPD{} compiles 54/150 tasks (36.0\%) versus 43/150 (28.7\%) for \MethodSFT{} and 48/150 (32.0\%) for \MethodRL{}, with conditional scores of 3.7\%, 9.3\%, 8.9\%, and 10.8\% (\MethodRLOPD{}, $n=50$). Because compiled subsets differ, restricting to tasks co-compiled with \MethodSFT{} yields 11.2\% vs.\ 12.3\% for \MethodRL{} ($n=20$), 6.8\% vs.\ 11.6\% for \MethodOPD{} ($n=17$), and 16.2\% vs.\ 14.4\% for \MethodRLOPD{} ($n=20$). Larger open-weight models pair higher compilation with 46.1\% (\textsc{Llama-3.1-70B-Instruct}, $n=81$) to 98.3\% (\textsc{Qwen3.8-27B}, $n=126$) conditional score.

\begin{figure}[t]
  \centering
  \includegraphics[width=\columnwidth]{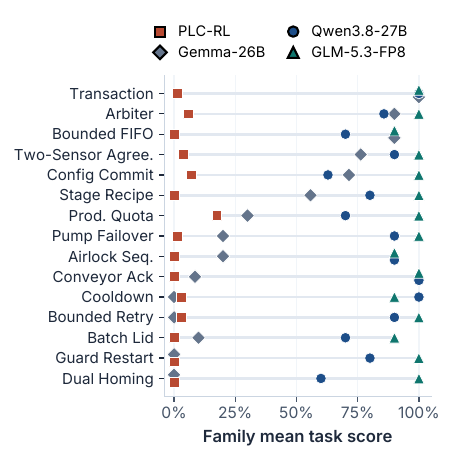}
  \caption{Per-family entry-bound scores across 15 \StratumTwo{} archetypes ordered by \textsc{Gemma-4-26B-A4B} $+0.5\times$\textsc{Qwen3.8-27B} (ties offset).}
  \label{fig:family_profile}
\end{figure}

\subsection{Performance Across Control Archetypes}
\label{sec:ana_families}
Figure~\ref{fig:family_profile} disaggregates the 15 \StratumTwo{} families. \textsc{Gemma-4-26B-A4B} scores 100.0\% on tagged transactions, 90.0\% on resource arbiters and bounded FIFO queues, and 76.2\% on two-sensor agreement, yet 0.0\% on dual-axis homing, guarded restart, bounded retry, and thermal cooldown. \textsc{Qwen3.8-27B} (60.0\%--100.0\%) and \textsc{GLM-5.3-FP8} (90.0\%--100.0\%) score positively on every family, whereas \MethodRL{} scores 0.0\% on seven of 15 families and peaks at 17.5\% on production quota (41.2\% of its \StratumTwo{} total).

\begin{figure}[t]
  \centering
  \includegraphics[width=\columnwidth]{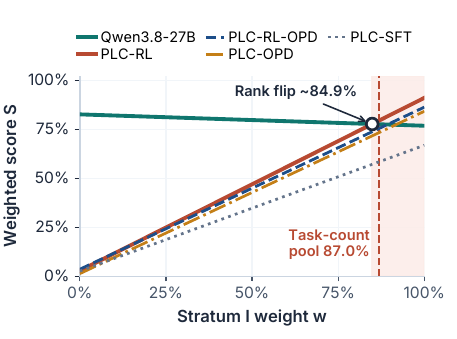}
  \caption{Mixture sensitivity $S(w) = w S_C + (1-w) S_D$ for fixed predictions, marking rank flip at $w^\star \approx 84.9\%$ below task-count pooling at $87.0\%$.}
  \label{fig:mixture_inversion}
\end{figure}

\subsection{Mixture Weight and Rank Sensitivity}
\label{sec:ana_mixture}
With $S_C, S_D$ denoting \StratumOne{} and \StratumTwo{} entry-bound mean task scores, Figure~\ref{fig:mixture_inversion} sweeps $S(w) = w S_C + (1-w) S_D$ for fixed predictions. Between \MethodRL{} $(90.99, 2.83)$ and \textsc{Qwen3.8-27B} $(76.77, 82.57)$, ranks cross at $w^\star \approx 0.849$ ($0.8487$, $S=77.6\%$; joint pair/family cluster bootstrap 95\% CI $[79.5\%, 90.6\%]$). Unweighted task-count pooling ($w = 1000/1150 \approx 0.870$) places \MethodRL{} $+1.96$\,pp above \textsc{Qwen3.8-27B} (79.5\% vs.\ 77.5\%; 95\% CI $[-3.28, +7.32]$\,pp spans zero; 890 vs.\ 884 full passes), whereas scheduled-scan weighting ($w = 0.623$) yields 57.7\% vs.\ 79.0\% and $w=0.50$ yields 46.9\% vs.\ 79.7\%.

\begin{figure}[t]
  \centering
  \includegraphics[width=\columnwidth]{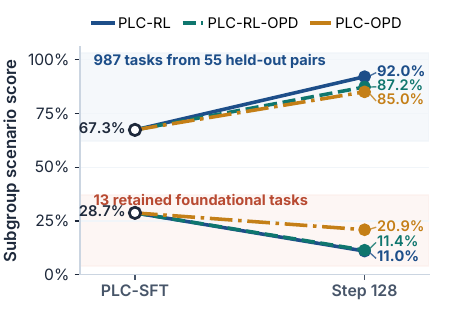}
  \caption{Before/after \StratumOne{} subgroup scores (\MethodSFT{} to step 128) on 987 held-out pair tasks versus 13 retained tasks.}
  \label{fig:subgroup_divergence}
\end{figure}

\subsection{Subgroup Divergence Within \StratumOne{}}
\label{sec:ana_subgroups}
Figure~\ref{fig:subgroup_divergence} compares \MethodSFT{} against step-128 endpoints across \StratumOne{}'s two subgroups. On the 987 tasks from 55 held-out pairs, \MethodRL{}, \MethodRLOPD{}, and \MethodOPD{} rise from 67.3\% to 92.0\%, 87.2\%, and 85.0\% (55-pair cluster bootstrap $\Delta$ 95\% CIs $[+18.7, +31.0]$, $[+14.0, +25.9]$, $[+12.6, +22.9]$\,pp; \MethodRL{} pair W/T/L 44/5/6, minimum pair \tok{average:vote} at 61.1\%, full passes 629 to 890). On the 13 retained tasks, mean scores shift from 28.7\% to 11.0\%, 11.4\%, and 20.9\% (leave-one-task-out \MethodRL{}$-$\MethodSFT{} range $[-19.2, -10.9]$\,pp), with executables moving from 8 (\MethodSFT{}, \MethodOPD{}) to 4 (\MethodRL{}, \MethodRLOPD{}; paired \MethodSFT{}$-$\MethodRL{} compilation has 4 losses and 0 gains, two-sided exact McNemar $p=0.125$).

\section{Related Work}
\label{sec:related}

\subsection{Industrial Control Code Synthesis}
Automated programmable logic controller synthesis has paired natural-language specifications with iterative compiler, static-analyzer, and formal verifier repair loops to reduce syntax and property errors in IEC~61131-3 Structured Text~\citep{iec61131_3_2013,llm4plc2024}. Recent cyclic benchmarks evaluate runtime behavior more directly: CycleBench~\citep{cyclebench2026} specifies POU interfaces and separates compilation from scan-by-scan execution checks, while PLCWorld~\citep{plcworld2026} measures task completion and safety violations in closed-loop plant simulation. Complementing iterative-repair workflows~\citep{llm4plc2024}, single-contract scan-by-scan suites~\citep{cyclebench2026}, and closed-loop plant benchmarks~\citep{plcworld2026}, our open-loop benchmark differs along two axes: scoring one prediction per task without correctness retries under both specified \tok{DUT} and entry-bound callers across 743,687 scheduled simulated 10\,ms scans, and pairing primitive-pair holdouts with multi-rule coordination and recovery tasks in a controlled transfer audit.

\subsection{Verification and Post-Training}
Execution-based code benchmarks have highlighted evaluation sensitivities to test coverage, contamination, and repository context~\citep{chen2021evaluating,austin2021program,evalplus2023,livecodebench2024,jimenez2024swebench}, while compositional generalization benchmarks show that neural models can recombine familiar local components without extrapolating across structural shifts~\citep{keysers2020measuring}. On-policy reinforcement learning with verifiable rewards such as GRPO~\citep{deepseekmath2024,deepseek2025r1} and on-policy self-distillation from privileged context~\citep{opsd2026} have improved mathematical and code reasoning, though recent analyses note objective and baseline subtleties in self-distillation for thinking models~\citep{rethinkingopsd2026}. Within our single-seed 128-update 7B setting, updates on two-primitive compositions substantially improve held-out pair composition with little observed improvement on coordination and recovery under these fixed recipes, motivating dual-contract and per-stratum reporting.

\section{Conclusion}
\label{sec:conclusion}

Across 1,150 Chinese-language Structured Text tasks, 743,687 scheduled simulated 10\,ms scans, and 29 generation configurations, we separately measured caller-binding score recovery and cross-stratum adaptation in cyclic control code generation. Rebinding only the caller to a sole eligible declared block recovers up to 73.3 percentage points of \StratumTwo{} mean task score without editing generated code, alongside separate block-name, compilation, and full-pass diagnostics. In our single-seed 128-update \textsc{Qwen2.5-7B-Instruct} study from \MethodSFT{}, \MethodRL{} rises from 66.8\% to 91.0\% on \StratumOne{} while adapted 7B scores remain at 1.3\% to 3.6\% on \StratumTwo{}, where 405 of 600 outputs (67.5\%) yield no executable and 194 of 195 executables fail at least one scenario (143 already on scan~0). Both strata contain input-history dependencies, and our fixed-configuration comparisons leave training distribution, task coupling, and generation budget intertwined; for the fixed \MethodRL{} and \textsc{Qwen3.8-27B} predictions, aggregate rank flips at a \StratumOne{} weight of $\approx 84.9\%$, motivating joint reporting of both contracts and both strata alongside any pooled score.

\par\pagebreak
\section*{Limitations}
Our benchmark and post-training study operate on deterministic open-loop simulated 10\,ms input traces rather than closed-loop physical plant feedback or real-time PLC hardware clocks. Although every reference solution in \StratumOne{} and \StratumTwo{} agrees with an independent Python state implementation and passes internal checks against 1,520 compile-valid negative controls and declared behavioral mutants (used as construction admission gates rather than an external held-out defect sample), all tasks are authored or generator-structured specifications in Chinese rather than field-commissioned plant code audited by external automation engineers, and 138 foundational training units share model-assisted authoring ancestry prior to verification. Furthermore, our cross-model evaluation compares recorded single-pass serving setups across unequal parameter scales, thinking budgets, and hosted routes without equalizing inference compute, isolating prompt-language or output-cap sensitivity, or independently verifying upstream weights on the two hosted \textsc{GLM-5.3} routes. Finally, our 7B adaptation study compares fixed single-seed 128-update endpoints from \MethodSFT{} over 142 unique two-primitive tasks—incorporating a clarified compilation header and TON \tok{Active} wording relative to static SFT without a matched continued-SFT baseline, multi-seed replication, or multi-stage coordination supervision—so differences across \MethodSFT{}, \MethodRL{}, \MethodOPD{}, and \MethodRLOPD{} reflect fixed recipe endpoints rather than isolated algorithmic causality.

\section*{Ethical Considerations}
Programmable logic controllers govern physical actuators, thermal loops, and safety interlocks where invalid initial transitions or premature lockout exits can damage equipment or endanger operators. All task prompts, stimulus traces, and execution harnesses in this work are synthetic laboratory artifacts containing zero proprietary plant code, infrastructure schematics, or personal data; during evaluation and teacher-reference screening, only these synthetic Chinese task prompts were transmitted to the four evaluated external API routes, and pre-validated teacher references used in self-distillation derive exclusively from synthetic training tasks authorized for research release. Empirically, neither clean native compilation nor high pooled scores on modular compositions ensures reliable coordination or fault-recovery behavior: language-model-generated Structured Text must never be deployed on physical controllers without formal verification, hardware-in-the-loop testing, and review by qualified control engineers.

\bibliography{references}

\clearpage
\appendix
\section{Full 29-Configuration Ledger}
\label{app:leaderboard}

Table~\ref{tab:full_leaderboard} archives all 29 configurations across all 1,150 tasks (33,350 pairs). Alongside specified-caller (\emph{Strict}) and entry-bound (\emph{Bound}) mean task scores (\%) on \StratumOne{} and \StratumTwo{}, it reports entry-bound compiled (\emph{Cmp.}) and all-scenario passing (\emph{Full}) task counts out of 150, conditional mean task score (\%) among compiled tasks (\emph{Cond.}, \na{} when \emph{Cmp.} $=0$), entry-bound score (\%) on \emph{Cal30}—an exploratory 30-task two-per-family subset (variants \tok{00}, \tok{01}) inspected after the four local adapted 7B runs and prior to hosted \textsc{GLM-5.3} generation—and the 1,150-task pooled score (\emph{Pool}, \%). \emph{Cal30} slices existing \StratumTwo{} predictions (reusing prior 30-task responses for \textsc{GLM-5.3-FP8} and untuned \textsc{Qwen2.5-7B-Instruct}) without duplicating weight in \emph{Pool}.

Comparing paired configurations in Table~\ref{tab:full_leaderboard} highlights three supplementary observations. First, under identical BF16 weights on \textsc{Qwen3.5-9B}, auto-allocated BF16 KV cache (\textsc{Qwen3.5-9B-BF16KV}) versus explicit FP8 E4M3 KV cache (\textsc{Qwen3.5-9B-FP8KV}) yields 13.4\% versus 12.8\% on \StratumOne{} while shifting \StratumTwo{} compilation from 15 to 27 tasks and entry-bound score from 5.6\% to 9.1\% (conditional score 55.7\% vs.\ 50.6\%). Second, across the Qwen3-30B-A3B MoE variants under their respective templates and decoding presets (Table~\ref{tab:serving_contracts}), \textsc{Qwen3-30B-A3B-Think} (\tok{Thinking-2507}) scores 26.3\% and 22.4\% versus 4.3\% and 4.8\% for \textsc{Qwen3-30B-A3B-Inst} (\tok{Instruct-2507}), while \textsc{Qwen3-Coder-30B-A3B} compiles 82/150 \StratumTwo{} tasks for 29.3\%. Third, \textsc{GLM-5.3-FP8} (direct SGLang endpoint returning \tok{GLM-5.3} with recorded \tok{fp8\_e4m3} KV-cache storage) and \textsc{GLM-5.3-FP16} (passthrough gateway endpoint returning \tok{glm-5.3-siflow}) denote two distinct nominal-precision hosted API deployments whose upstream server weight tensors are not independently verified; they emit sole \tok{DUT} identifiers on 73 and 92 of 150 \StratumTwo{} tasks, yielding 47.3\% versus 60.7\% strict task score, 97.3\% versus 92.7\% entry-bound score, and 100.0\% conditional score across their 146 and 139 compiled tasks.

\begin{table*}[t]
\centering
\fontsize{7.5}{9.0}\selectfont
{\tightbooktabs
\setlength{\tabcolsep}{4.5pt}
\begin{tabularx}{\textwidth}{L l r r r r r r r r r}
\toprule
& & \multicolumn{2}{c}{\textbf{\StratumOne{}, \%}} & \multicolumn{6}{c}{\textbf{\StratumTwo{}: Coordination \& Recovery}} & \textbf{All} \\
\cmidrule(lr){3-4} \cmidrule(lr){5-10} \cmidrule(l){11-11}
\textbf{Configuration} & \textbf{Tier} & \textbf{Strict} & \textbf{Bound} & \textbf{Strict} & \textbf{Bound} & \textbf{Cmp.} & \textbf{Cond.} & \textbf{Full} & \textbf{Cal30} & \textbf{Pool} \\
\midrule
\textsc{DeepSeek-V4.1-Flash}     & Frontier & \textbf{99.8} & \textbf{99.8} & \textbf{80.6} & 95.2 & 143 &  99.9 & 142 & 96.2 & \textbf{99.2} \\
\textsc{GLM-5.3-FP8}             & Frontier & 98.3 & 98.3 & 47.3 & \textbf{97.3} & \textbf{146} & \textbf{100.0} & \textbf{146} & \textbf{96.7} & 98.2 \\
\textsc{Kimi-K2.7-Code}          & Frontier & 16.2 & 93.0 &  0.7 & 74.0 & 115 &  96.5 & 108 & 75.7 & 90.5 \\
\textsc{Gemma-4-31B}             & Open     &  0.5 & 95.7 &  0.0 & 32.0 &  55 &  87.3 &  45 & 30.0 & 87.4 \\
\textsc{GLM-5.3-FP16}            & Frontier & 85.3 & 85.3 & 60.7 & 92.7 & 139 & \textbf{100.0} & 139 & 93.3 & 86.3 \\
\textsc{Gemma-4-26B-A4B}         & Open     & 83.2 & 86.1 &  2.7 & 38.1 &  63 &  90.8 &  50 & 43.3 & 79.9 \\
\rowcolor{RowHighlight}
\MethodRL{}                      & Adapted  & 91.0 & 91.0 &  2.8 &  2.8 &  48 &   8.9 &   0 &  2.1 & 79.5 \\
\rowcolor{RowHighlight}
\textsc{Qwen3.8-27B}             & Open     & 76.8 & 76.8 & 82.6 & 82.6 & 126 &  98.3 & 122 & 78.6 & 77.5 \\
\textsc{Qwen3.6-27B}             & Open     & 82.8 & 82.8 & 40.9 & 40.9 &  63 &  97.3 &  59 & 44.3 & 77.4 \\
\rowcolor{RowHighlight}
\MethodRLOPD{}                   & Adapted  & 86.2 & 86.2 &  3.6 &  3.6 &  50 &  10.8 &   1 &  2.7 & 75.5 \\
\rowcolor{RowHighlight}
\MethodOPD{}                     & Adapted  & 84.1 & 84.1 &  1.3 &  1.3 &  54 &   3.7 &   0 &  0.8 & 73.3 \\
\textsc{gpt-oss-20B}             & Open     & 70.0 & 70.0 & 46.9 & 47.5 &  78 &  91.4 &  63 & 41.8 & 67.1 \\
\textsc{Qwen3.6-35B-A3B}         & Open     & 58.0 & 62.5 & 28.6 & 38.4 &  68 &  84.8 &  48 & 48.2 & 59.3 \\
\rowcolor{RowHighlight}
\MethodSFT{}                     & Adapted  & 66.8 & 66.8 &  2.7 &  2.7 &  43 &   9.3 &   0 &  1.7 & 58.4 \\
\textsc{Nemotron-Cascade-30B}    & Open     & 41.6 & 41.6 & 16.6 & 17.2 &  38 &  68.0 &  16 & 16.5 & 38.4 \\
\textsc{Qwen3-30B-A3B-Think}     & Open     & 26.3 & 26.3 & 22.4 & 22.4 &  49 &  68.7 &  20 & 14.3 & 25.8 \\
\textsc{Qwen3-Coder-30B-A3B}     & Open     & 23.2 & 23.2 & 29.3 & 29.3 &  82 &  53.6 &  23 & 25.6 & 24.0 \\
\textsc{GLM-4.7-Flash}           & Open     &  1.6 & 17.0 &  1.2 & 13.9 &  54 &  38.5 &   9 & 10.7 & 16.6 \\
\textsc{Llama-3.1-70B-Instruct}  & Open     & 11.3 & 11.3 & 24.9 & 24.9 &  81 &  46.1 &  16 & 28.0 & 13.1 \\
\textsc{Qwen3.5-9B-BF16KV}       & Open     & 13.4 & 13.4 &  5.6 &  5.6 &  15 &  55.7 &   4 &  4.3 & 12.4 \\
\textsc{Qwen3.5-9B-FP8KV}        & Open     & 12.8 & 12.8 &  9.1 &  9.1 &  27 &  50.6 &   8 &  9.0 & 12.3 \\
\textsc{Qwen3-30B-A3B-Inst}      & Open     &  4.3 &  4.3 &  4.8 &  4.8 &  20 &  35.9 &   2 &  4.8 &  4.4 \\
\textsc{Qwen3-4B-Instruct}       & Open     &  2.0 &  2.0 &  4.1 &  4.1 &  34 &  18.2 &   0 &  2.7 &  2.3 \\
\textsc{R1-Distill-Qwen-14B}     & Open     &  1.1 &  1.1 &  2.2 &  2.2 &  10 &  32.7 &   1 &  2.4 &  1.2 \\
\textsc{Qwen3.5-4B}              & Open     &  0.2 &  0.2 &  1.3 &  1.3 &   5 &  40.0 &   1 &  0.0 &  0.4 \\
\textsc{Qwen2.5-7B-Instruct}     & Untuned  &  0.3 &  0.3 &  0.0 &  0.0 &   3 &   0.0 &   0 &  0.0 &  0.2 \\
\textsc{Mixtral-8x7B-Inst}       & Open     &  0.0 &  0.0 &  0.1 &  0.1 &   2 &   7.1 &   0 &  0.0 &  0.0 \\
\textsc{R1-Distill-Qwen-7B}      & Open     &  0.0 &  0.0 &  0.0 &  0.0 &   0 &   \na &   0 &  0.0 &  0.0 \\
\textsc{OpenThinker3-7B}         & Open     &  0.0 &  0.0 &  0.0 &  0.0 &   0 &   \na &   0 &  0.0 &  0.0 \\
\bottomrule
\end{tabularx}}
\caption{Complete evaluation ledger for all 29 configurations ordered by pooled task-count score (\emph{Pool}, \%). Strict, Bound, Cond., Cal30, and Pool are mean task percentages (\%); Cmp.\ and Full are task counts out of 150 under entry-bound invocation; \na{} denotes undefined conditional score when zero tasks compile (\emph{Cmp.} $=0$).}
\label{tab:full_leaderboard}
\end{table*}

\section{Fifteen Coordination and Recovery Archetypes}
\label{app:families}

\begin{table*}[t]
\centering
\fontsize{7.5}{9.0}\selectfont
{\tightbooktabs
\begin{tabularx}{\textwidth}{l l L r}
\toprule
\textbf{Control Archetype} & \textbf{State Tracked by Reference} & \textbf{Observable Cross-Scan Specification and Fault/Recovery Rule} & \textbf{Tasks} \\
\midrule
Airlock Sequence        & Stage, dwell age               & Directional interlock with Reset-cleared latched door, Abort, and timeout faults & 10 \\
Resource Arbiter        & Owner, lease age, grants       & Single-owner leases with same-scan handoff and fixed or rotating priority by variant & 10 \\
Batch Lid Interlock     & Stage, phase age               & Fill, mix, and drain with lid interlocks; opening during mixing pauses or faults by variant & 10 \\
Bounded Retry           & State, wait age, attempts      & Timed command retries with variant-specific rearming and Reset/Abort-cleared lockout & 10 \\
Atomic Config Commit    & Staged bounds, pending, rev.   & Stage bounds then apply atomically; invalid staging preserves or discards pending bounds & 10 \\
Conveyor Handshake      & Stage, wait age                & Feed, offer, and transfer with jam/timeout faults and pulsed or Start-held completion & 10 \\
Dual-Axis Homing        & Stage, wait age                & Sequential X/Y homing in either order; Stop, timeout, or Permit loss during motion faults & 10 \\
Bounded FIFO Queue      & Queue elements, count, popped  & Bounded FIFO with variant-specific push/pop order and per-scan success and overflow flags & 10 \\
Guarded Restart         & Stage, safe-hold age           & EStop latches fault; open guard faults or inhibits restart; recovery requires safe hold and Ack & 10 \\
Production Quota        & Accepted, scrapped, batch      & Quota counting with Reject priority and variant-specific event handling on NewBatch & 10 \\
Pump Failover           & State, miss age, failed A/B    & Feedback timeout switches pumps; Demand loss clears State/Age and may retain failure flags & 10 \\
Multi-Stage Recipe      & State, ticks, delivered, total & Prefill, pulse dosing, and soak; Pause suspends or cancels active recipes by variant & 10 \\
Two-Sensor Agreement    & Last valid, disagree, recover  & Dual-input SensorA/B agreement holding last valid value with Reset or sustained recovery & 10 \\
Tagged Transaction      & State, age, tag latch, edges   & Request-edge tag capture, matching level or rising-edge Ack, timeout, and release wait & 10 \\
Thermal Cooldown        & State, cooldown age, prev run  & Post-run fan cooldown countdown and separate OverTemp lockout cleared only by Reset & 10 \\
\bottomrule
\end{tabularx}}
\caption{Specification of the 15 authored coordination and recovery archetypes in \StratumTwo{} verified directly against task interfaces and instructions, totaling 150 tasks, 1,100 scenarios, 280,540 scheduled scans, 390 boundary anchors, and 520 behavioral mutants.}
\label{tab:family_specs}
\end{table*}

\begin{table*}[t]
\centering
\fontsize{7.6}{9.1}\selectfont
{\tightbooktabs
\setlength{\tabcolsep}{4.1pt}
\begin{tabularx}{\textwidth}{L r r r r r r r r r}
\toprule
\textbf{Control Archetype} & \textbf{GLM-FP8} & \textbf{DS-V4.1} & \textbf{Kimi-2.7} & \textbf{Q3.8-27B} & \textbf{Gem-26B} & \textbf{\MethodSFT{}} & \textbf{\MethodOPD{}} & \textbf{\MethodRL{}} & \textbf{RL-OPD} \\
\midrule
Airlock Sequence        &  90.0 &  90.0 &  60.0 &  90.0 &  20.0 &  0.0 &  0.0 &  0.0 &  0.0 \\
Resource Arbiter        & 100.0 & 100.0 & 100.0 &  85.7 &  90.0 &  2.9 &  1.4 &  5.7 &  0.0 \\
Batch Lid Interlock     &  90.0 &  80.0 &  50.0 &  70.0 &  10.0 &  0.0 &  0.0 &  0.0 &  0.0 \\
Bounded Retry           & 100.0 & 100.0 &  30.0 &  90.0 &   0.0 &  4.3 &  7.1 &  2.9 &  7.1 \\
Atomic Config Commit    & 100.0 & 100.0 & 100.0 &  62.9 &  71.4 &  8.6 &  2.9 &  7.1 & 18.6 \\
Conveyor Handshake      & 100.0 & 100.0 &  67.1 & 100.0 &   8.6 &  0.0 &  0.0 &  0.0 &  0.0 \\
Dual-Axis Homing        & 100.0 &  98.6 &  84.3 &  60.0 &   0.0 &  0.0 &  0.0 &  0.0 &  0.0 \\
Bounded FIFO Queue      &  90.0 & 100.0 &  90.0 &  70.0 &  90.0 &  1.7 &  0.0 &  0.0 &  0.0 \\
Guarded Restart         & 100.0 &  90.0 &  90.0 &  80.0 &   0.0 &  0.0 &  0.0 &  0.0 &  1.4 \\
Production Quota        & 100.0 &  90.0 &  90.0 &  70.0 &  30.0 & 21.2 &  8.8 & 17.5 & 13.8 \\
Pump Failover           & 100.0 & 100.0 &  50.0 &  90.0 &  20.0 &  0.0 &  0.0 &  1.4 & 10.0 \\
Multi-Stage Recipe      & 100.0 &  90.0 &  88.6 &  80.0 &  55.7 &  0.0 &  0.0 &  0.0 &  0.0 \\
Two-Sensor Agreement    & 100.0 & 100.0 & 100.0 &  90.0 &  76.2 &  1.2 &  0.0 &  3.8 &  0.0 \\
Tagged Transaction      & 100.0 & 100.0 & 100.0 & 100.0 & 100.0 &  0.0 &  0.0 &  1.2 &  0.0 \\
Thermal Cooldown        &  90.0 &  90.0 &  10.0 & 100.0 &   0.0 &  0.0 &  0.0 &  2.9 &  2.9 \\
\midrule
\rowcolor{RowHighlight}
\textbf{15-Family Mean, \%} & \textbf{97.3} & \textbf{95.2} & \textbf{74.0} & \textbf{82.6} & \textbf{38.1} & \textbf{2.7} & \textbf{1.3} & \textbf{2.8} & \textbf{3.6} \\
\bottomrule
\end{tabularx}}
\caption{Per-family entry-bound mean task score (\%) across all 15 \StratumTwo{} archetypes (GLM-FP8: \textsc{GLM-5.3-FP8}; DS-V4.1: \textsc{DeepSeek-V4.1-Flash}; Kimi-2.7: \textsc{Kimi-K2.7-Code}; Q3.8-27B: \textsc{Qwen3.8-27B}; Gem-26B: \textsc{Gemma-4-26B-A4B}; RL-OPD: \MethodRLOPD{}).}
\label{tab:family_matrix}
\end{table*}

Table~\ref{tab:family_specs} documents the 15 coordination and recovery archetypes in \StratumTwo{}, each instantiated across 10 policy and parameter variants (varying thresholds, priority rules, edge/level triggers, and recovery policies) to form 150 tasks, 1,100 scenarios, and 280,540 scheduled simulated 10\,ms scans (with \emph{Multi-Stage Recipe} accounting for 109,998 scheduled scans). Admission generates expected traces via an independent Python state model, then verifies that the native C reference passes all scenarios, checks two to three boundary anchors per task (390 total), and confirms that three to five compile-valid behavioral mutants per task (520 total) each fail at least one native scenario. In \emph{Bounded FIFO Queue}, variants \tok{05}--\tok{09} specify push-then-pop order at the top of the prompt (matching references and oracles) while retaining a shared trailing note mentioning prior pop; excluding those five tasks leaves 7B vs.\ \textsc{Qwen3.8-27B} scores unchanged in direction ($1.4\%$--$3.7\%$ vs.\ $82.0\%$).

Table~\ref{tab:family_matrix} reports per-family entry-bound mean task scores across nine configurations. Inspecting compiled adapted-7B failures illustrates distinct defect patterns across short and multi-step scenarios: (i) trailing unconditional state overwrites before \tok{END\_FUNCTION\_BLOCK} (e.g., \MethodRL{} on \tok{v16\_airlock\_sequence\_00}, failing at scan~0); (ii) missing sticky lockout retention on non-reset scans (e.g., \MethodOPD{} passes 4 of 7 scenarios overall on \tok{v16\_bounded\_retry\_04}, but in \tok{all\_retries\_exhausted} leaves \tok{State=4} for \tok{1} at scan~29 with \tok{Reset=Abort=0}); and (iii) 11 runtime array-bounds exits across four compiled \emph{Bounded FIFO Queue} programs (nine below the lower bound and two above the upper bound across \MethodSFT{} \tok{v16\_fifo\_03} and \MethodRL{} \tok{v16\_fifo\_02}, \tok{03}, \tok{06}).

\section{Corpus and Decontamination Audit}
\label{app:provenance}

Table~\ref{tab:corpus_audit} summarizes the provenance and split structure of our 7B training and evaluation data. The 10,000-example supervised corpus derives from 2,034 Structured Text units: 565 examples from 147 foundational single-module corpus units (distinct from the 13 inherited foundational evaluation tasks in \StratumOne{}) and 9,435 examples expanding 1,887 synthetic two-primitive units across five tasks (synthesis, explanation, trace prediction, bug repair, and completion). Across all $\binom{20}{2}=190$ unordered primitive pairs, group-disjoint splitting assigns 122 pairs (732 topologies, 1,702 synthetic units; 8,510 synthetic + 493 foundational = 9,003 examples) to training, 13 pairs (78 topologies, 185 synthetic units; 925 synthetic + 72 foundational = 997 examples) to validation (135 non-test pairs total), and 55 pairs (329 topologies, 987 tasks) to \StratumOne{} evaluation. Every synthetic unit and \StratumOne{} reference passes native C and Python oracle agreement and 20-primitive anchor checks. Between static SFT (\tok{v5}) and on-policy training/\StratumOne{} evaluation (\tok{v5.1}), 126 \StratumOne{} test TON prompts (plus 17 unique TON tasks / 30 rows in the on-policy pool) received a wording clarification on \tok{Active} without altering interfaces or expected outputs, and on-policy prompts prepended a shared compilation header.

For on-policy training, we freeze a 256-row subset from the 1,702 training synthesis units covering 142 unique tasks across 87 pairs (124 tasks appearing once per pass and 18 appearing 7--9 times): 128 rows attach gold references and 128 rows repeat 18 execution-verified \textsc{GLM-5.3} solutions frozen at pool construction (longest student prompt 755 tokens; longest teacher prompt 1,341 tokens). All three branches execute two shuffled passes over this 256-row pool sharing the exact 128-batch prompt sequence across arms and are evaluated strictly at step 128. Prior to generating predictions for \StratumTwo{}, benchmark tasks and references were hash-frozen (\tok{2026-11-09 07:02:25 UTC}), and identifier $\alpha$-normalized comparisons (stripping comments, normalizing case/whitespace, and canonically renaming non-reserved identifiers) verified zero duplicate references against training or \StratumOne{}.

\begin{table}[t]
\centering
\fontsize{7.7}{9.2}\selectfont
{\tightbooktabs
\setlength{\tabcolsep}{4.3pt}
\begin{tabularx}{\columnwidth}{L r}
\toprule
\textbf{Corpus \& Decontamination Metric} & \textbf{Verified Value} \\
\midrule
Supervised multi-task corpus size & 10,000 \\
Train / group-disjoint val examples & 9,003 / 997 \\
Underlying corpus units (147 base + 1,887 syn.) & 2,034 \\
Synthetic multi-task / base corpus examples & 9,435 / 565 \\
Train / val / held-out \StratumOne{} pairs & 122 / 13 / 55 \\
On-policy pool rows / unique tasks (pairs) & 256 / 142 (87) \\
Identifier $\alpha$-normalized \StratumTwo{} duplicates & 0 \\
\rowcolor{RowHighlight}
\MethodRL{} Ret.\ / Syn.\ full-task passes & 0/13 vs.\ 890/987 \\
\bottomrule
\end{tabularx}}
\caption{Provenance and split audit for the 7B supervised and on-policy adaptation corpora.}
\label{tab:corpus_audit}
\end{table}

\section{Optimization and Runtime Contracts}
\label{app:runtime}

Tables~\ref{tab:hyperparams}, \ref{tab:runtime_spec}, and~\ref{tab:serving_contracts} archive the optimization schedules, compilation and scan-replay rules, and recorded serving parameters across all 29 configurations. In Table~\ref{tab:hyperparams}, \MethodSFT{} updates all 7.62B parameters of Qwen2.5-7B-Instruct in BF16 using ms-swift~3.12.6~\citep{swift2024} and DeepSpeed~0.17.6 ZeRO-2 on two H20 GPUs for one epoch (2,296 packed sequences, batch size 16, 144 updates) at peak learning rate $10^{-5}$, cosine decay, 5\% warmup, weight decay 0.01, gradient clip 1.0, pack cap 3,072, max sample 2,592 tokens, and seed 42. Each on-policy branch runs in ms-swift~4.6.0 with ZeRO-2 on four H20 GPUs for 128 updates (16 completions/update, $G=4$, 512 prompt exposures) at peak learning rate $5\times 10^{-7}$ after 2 warmup steps, seed 15042, temperature 0.8, top-$p$ 0.95, total sequence cap 12,288, generation cap 8,192 tokens, GRPO clip $\epsilon=0.2$, and $\beta=0.01$.

\begin{table}[t]
\centering
\fontsize{7.6}{9.1}\selectfont
{\tightbooktabs
\setlength{\tabcolsep}{3.6pt}
\begin{tabularx}{\columnwidth}{L r r}
\toprule
\textbf{Hyperparameter} & \textbf{\MethodSFT{}} & \textbf{On-Policy Arms} \\
\midrule
Tuned parameters & 7.62B full & 7.62B full \\
Precision \& ZeRO & BF16 / ZeRO-2 & BF16 / ZeRO-2 \\
GPU allocation & 2 $\times$ H20 & 4 $\times$ H20 \\
Optimizer updates & 144 & 128 \\
Peak learning rate & $1.0 \times 10^{-5}$ & $5.0 \times 10^{-7}$ \\
Schedule \& warmup & Cosine, 5\% & Const., 2 steps \\
Weight decay / clip & 0.01 / 1.0 & 0.01 / 1.0 \\
SFT pack / max sample & 3,072 / 2,592 & \na \\
On-policy seq.\ / gen.\ cap & \na & 12,288 / 8,192 \\
Group rollouts $G$ & \na & 4 at $T=0.8$ \\
GRPO clip / KL $\beta$ & \na & $[0.8, 1.2]$ / 0.01 \\
\rowcolor{RowHighlight}
Distill weight $\lambda$ & \na & 0.0 or 0.1 \\
\bottomrule
\end{tabularx}}
\caption{Full-parameter optimization schedules for supervised initialization and single-seed 128-update branches.}
\label{tab:hyperparams}
\end{table}

\begin{table}[t]
\centering
\fontsize{7.5}{9.0}\selectfont
{\tightbooktabs
\begin{tabularx}{\columnwidth}{l L}
\toprule
\textbf{Stage} & \textbf{Execution Harness Specification} \\
\midrule
Source gate & Reject empty or $>100{,}000$-char text, NUL bytes, brace blocks, and line-leading \tok{\#include}/\tok{\#define}; check I/O types. \\
ST compiler & MatIEC \tok{3a41303bcb4e} translating ST to C99 after fence extraction and \tok{//} line-comment stripping. \\
Native build & GCC C99 \tok{-O1 -lm -fsanitize=undefined,bounds -fno-sanitize-recover=all}. \\
Invocation & Strict links fixed \tok{DUT} caller; Bound rebinds caller symbols to a sole eligible declared block. \\
Scan loop & Fresh process per scenario ($k=0$, simulated $\Delta t=10$\,ms); inputs set pre-call, outputs read post-call. \\
Assertions & Finite check; exact on \tok{BOOL/INT/DINT}; $10^{-4}$ abs.\ (13 Ret.) or $10^{-4}+2\times 10^{-5}|y^\star|$ (987 Syn.) on \tok{REAL}. \\
Resource caps & 1\,GiB address space, 16\,MiB file cap, 10\,s ST / 20\,s C compile CPU, 2--3\,s scenario CPU (+3\,s wall). \\
\bottomrule
\end{tabularx}}
\caption{Native compilation, sanitizer, and simulated 10\,ms scan-replay rules across all 33,350 evaluations.}
\label{tab:runtime_spec}
\end{table}

\begin{table*}[t]
\centering
\fontsize{7.4}{8.8}\selectfont
{\tightbooktabs
\renewcommand{\arraystretch}{1.196}
\setlength{\tabcolsep}{4.6pt}
\begin{tabularx}{\textwidth}{L r c l l l l}
\toprule
\textbf{Configuration} & \textbf{Ctx/Out, Ki} & \textbf{Think} & \textbf{$T$ / top-$p$ / top-$k$} & \textbf{W / KV} & \textbf{Engine / TP} & \textbf{Kernel} \\
\midrule
\textsc{DeepSeek-V4.1-Flash}     & 256 / 64 & High   & Auto / 1.00 / Omitted & Unverified   & Hosted API       & Hosted \\
\textsc{GLM-5.3-FP8}             & 256 / 64 & On     & 1.00 / 1.00 / Omitted & Unverified   & Direct SGLang API& Hosted \\
\textsc{GLM-5.3-FP16}            & 256 / 64 & On     & 1.00 / 1.00 / Omitted & Unverified   & Gateway API      & Hosted \\
\textsc{Kimi-K2.7-Code}          & 256 / 64 & On     & 1.00 / 0.95 / Omitted & Unverified   & Hosted API       & Hosted \\
\textsc{Qwen3.8-27B}             & 256 / 64 & X-High & 1.00 / 0.95 / 20      & BF16 / Auto  & SGLang / 1       & FlashInfer \\
\textsc{Qwen3.6-27B}             & 256 / 64 & On     & 0.60 / 0.95 / 20      & BF16 / Auto  & SGLang / 1       & FlashInfer \\
\textsc{Qwen3.6-35B-A3B}         & 256 / 64 & On     & 0.60 / 0.95 / 20      & BF16 / Auto  & SGLang / 2       & FlashInfer \\
\textsc{Gemma-4-26B-A4B}         & 256 / 64 & On     & 1.00 / 0.95 / 64      & BF16 / Auto  & SGLang / 1       & FlashInfer/Triton \\
\textsc{Gemma-4-31B}             & 256 / 64 & On     & 1.00 / 0.95 / 64      & BF16 / Auto  & SGLang / 2       & Triton \\
\textsc{gpt-oss-20B}             & 128 / 64 & High   & 1.00 / 1.00 / Omitted & MXFP4+BF16 / Auto & SGLang / 1  & Triton \\
\textsc{Nemotron-Cascade-30B}    & 256 / 64 & On     & 1.00 / 0.95 / Omitted & BF16 / FP8   & SGLang / 1       & FlashAttn-3 \\
\textsc{Qwen3-30B-A3B-Think}     & 256 / 64 & On     & 0.60 / 0.95 / 20      & BF16 / Auto  & SGLang / 1       & FlashInfer \\
\textsc{Qwen3-Coder-30B-A3B}     & 256 / 64 & Off    & 0.70 / 0.80 / 20      & BF16 / Auto  & SGLang / 1       & FlashInfer \\
\textsc{Qwen3-30B-A3B-Inst}      & 256 / 64 & Off    & 0.70 / 0.80 / 20      & BF16 / Auto  & SGLang / 1       & FlashInfer \\
\textsc{Llama-3.1-70B-Instruct}  & 128 / 64 & Off    & 0.60 / 0.90 / Omitted & BF16 / Auto  & SGLang / 4       & FlashInfer \\
\textsc{GLM-4.7-Flash}           & 198 / 64 & On     & 1.00 / 0.95 / Omitted & BF16 / Auto  & SGLang / 1       & FlashInfer \\
\textsc{Qwen3.5-9B-BF16KV}       & 256 / 64 & On     & 0.60 / 0.95 / 20      & BF16 / Auto  & SGLang / 1       & FlashInfer \\
\textsc{Qwen3.5-9B-FP8KV}        & 256 / 64 & On     & 0.60 / 0.95 / 20      & BF16 / FP8   & SGLang / 1       & FlashInfer \\
\textsc{Qwen3.5-4B}              & 256 / 64 & On     & 0.60 / 0.95 / 20      & BF16 / Auto  & SGLang / 1       & FlashInfer \\
\textsc{Qwen3-4B-Instruct}       & 256 / 64 & Off    & 0.70 / 0.80 / 20      & BF16 / Auto  & SGLang / 1       & FlashInfer \\
\textsc{R1-Distill-Qwen-14B}     & 128 / 32 & On     & 0.60 / 0.95 / Omitted & BF16 / FP8   & SGLang / 1       & FlashInfer \\
\textsc{R1-Distill-Qwen-7B}      & 128 / 32 & On     & 0.60 / 0.95 / Omitted & BF16 / Auto  & SGLang / 1       & FlashInfer \\
\textsc{OpenThinker3-7B}         &  32 / 24 & On     & 0.60 / 0.95 / Omitted & BF16 / Auto  & SGLang / 1       & FlashInfer \\
\textsc{Mixtral-8x7B-Inst}       &  32 / 24 & Off    & 0.70 / 0.95 / Omitted & BF16 / Auto  & SGLang / 2       & FlashInfer \\
\rowcolor{RowHighlight}
\textsc{Qwen2.5-7B-Instruct}     & 128 / 8  & Off    & 0.70 / 0.80 / 20      & BF16 / BF16  & Transformers / 1 & FlashAttn-2 \\
\rowcolor{RowHighlight}
\textsc{Adapted 7B: SFT / RL / OPD / RL-OPD} & 128 / 8 & Off & 0.70 / 0.80 / 20 & BF16 / BF16 & Transformers / 1 & FlashAttn-2 \\
\bottomrule
\end{tabularx}}
\caption{Recorded request and serving parameters across all 29 configurations ($1\,\text{Ki} = 1{,}024$ tokens; hosted \textsc{GLM-5.3} model cards document 1,024\,Ki capacity and run at 256\,Ki request context, gateway capacity unverified; \tok{Omitted} indicates \tok{top\_k} not sent in the request payload). The 20 local SGLang~0.5.12 runs use fixed seed~42 (\tok{auto} KV matches weight dtype; \tok{FP8} sets \tok{fp8\_e4m3}); all five local Qwen2.5-7B runs (untuned \textsc{Qwen2.5-7B-Instruct} plus four adapted arms) use Transformers~4.56.2 with $4\times$ YaRN to 131,072 tokens, repetition penalty 1.05, and fixed seed~42.}
\label{tab:serving_contracts}
\end{table*}

\subsection{Serving and Decoding Governance}
Across the 20 local SGLang~0.5.12 configurations in Table~\ref{tab:serving_contracts}, each model runs under its native chat template with fixed request seed~42 (noting asynchronous server batching and cache reuse do not guarantee bitwise determinism) and one scored response per task. Three configurations (\textsc{Nemotron-Cascade-30B}, \textsc{Qwen3.5-9B-FP8KV}, and \textsc{R1-Distill-Qwen-14B}) explicitly set \tok{fp8\_e4m3} KV-cache storage, while the remaining 17 use SGLang \tok{auto} cache matching BF16 weights (\textsc{gpt-oss-20B} pairs MXFP4 expert weights with BF16 non-expert layers). Thinking tokens and final Structured Text share the completion cap: across all 29 configurations, responses hitting \tok{finish\_reason=length} (2,771 in \StratumOne{}, 491 in \StratumTwo{}; zero yielding executables) are scored directly. Across all five Qwen2.5-7B Transformers~4.56.2 runs, RoPE scales $4\times$ via YaRN ($32{,}768 \to 131{,}072$) with generation capped at $\min(8{,}192,\; 131{,}072 - \text{input} - 32)$. Hosted API clients retry only on transport, HTTP, or incomplete-stream errors (occurring on 12 \textsc{DeepSeek-V4.1-Flash}, 65 \textsc{GLM-5.3-FP16}, and 14 \textsc{Kimi-K2.7-Code} tasks in \StratumOne{}, and e.g.\ \tok{v16\_arbiter\_09} in \StratumTwo{}), and never retry on compilation or execution outcomes.

\subsection{Sanitizer and Numerical Rules}
Every MatIEC-translated C99 unit in Table~\ref{tab:runtime_spec} compiles with GCC \tok{-O1 -lm -fsanitize=undefined,bounds -fno-sanitize-recover=all}. Detected signed integer overflows or out-of-bounds array accesses abort the scenario process with a non-zero exit code ($R_{ij}^c = 0$), zeroing that scenario while isolating other scenarios in fresh processes starting at simulated $t_0 = 0$\,ms. Public outputs are checked for finiteness at every scheduled scan: discrete \tok{BOOL}, \tok{INT}, and \tok{DINT} outputs (including all \StratumTwo{} tasks) require exact numerical equality, whereas \tok{REAL} outputs in \StratumOne{} use absolute tolerance $10^{-4}$ across the 13 inherited retained tasks and $10^{-4} + 2\times 10^{-5}|y^\star|$ across all 987 extended-runtime synthesized tasks (249 array-bearing and 738 scalar-only interfaces). Across all 29 configurations, the 21.6M scheduled scan slots per contract correspond to 9.99M scheduled scans within compiled Entry-Bound scenarios (6.90M in \StratumOne{}, 3.10M in \StratumTwo{}).

\subsection{Statistical and Archive Provenance}
Uncertainty intervals in Table~\ref{tab:ablation} use a 50,000-replicate cluster bootstrap (\tok{default\_rng(160110)}) resampling the 15 \StratumTwo{} families as intact 10-task blocks with shared indices across arms to quantify uncertainty in the 15-family mean difference versus \MethodSFT{} for fixed single-seed checkpoints. For \StratumOne{} composition, we resample the 55 unordered pairs with replacement, retaining all tasks in each drawn pair and normalizing by sampled task count; in the joint sensitivity analysis, we hold the 13 foundational tasks fixed, weight the resampled composition mean by $987/1000$ within \StratumOne{}, independently resample the 15 \StratumTwo{} families, and share each of 50,000 draws across configurations to recompute the crossover and pooled gap. In Figure~\ref{fig:mixture_inversion}, $S(w) = w S_C + (1-w) S_D$ is plotted on a 201-point grid alongside the closed-form crossing $w^\star = (S_{D,\text{Q3.8}} - S_{D,\text{RL}}) / ((S_{C,\text{RL}} - S_{C,\text{Q3.8}}) + (S_{D,\text{Q3.8}} - S_{D,\text{RL}})) \approx 0.8487$ (archived on a 503-point grid). All 148 registered evaluation files match their recorded SHA-256 digests, and all 33,350 extracted candidates match the UTF-8 digests scored by Strict and Entry-Bound harnesses.

\section{Prompt and Entry-Binding Audit}
\label{app:prompt_binding}

Every user prompt in \StratumOne{} (mean 1,325 characters per Chinese-language message, including the I/O schema) and \StratumTwo{} (mean 1,435 characters) prepends a shared preamble. Abridged into English, it requires MatIEC IEC~61131-3 Structured Text, one complete \tok{FUNCTION\_BLOCK DUT}, exact \tok{VAR\_INPUT}/\tok{VAR\_OUTPUT} names, types, and bounds closed by \tok{END\_VAR}, internal variables in \tok{VAR} without \tok{BEGIN}, \tok{SRC\_TO\_DST} casts, semicolons and \tok{END\_FUNCTION\_BLOCK}, cross-scan state at 10\,ms ticks, and ST-only output (\StratumOne{} repeats \tok{FUNCTION\_BLOCK DUT} once in the body). Each \StratumTwo{} prompt specifies within-scan operation order (with single-phase-per-scan rules on staged sequences) and fixed I/O schemas.

Across 29,000 \StratumOne{} and 4,350 \StratumTwo{} responses, 0/1/multiple fences match 22,373/6,466/161 and 3,097/1,233/20 responses. Header parsing yields sole \tok{DUT} (22,326; 3,001), sole non-\tok{DUT} (2,872; 783), no detected header (3,693; 552, covering 2,666/2,771 and 351/491 length-limited responses, while 105 and 140 contain a header), and multiple blocks (109; 14). Among sole non-\tok{DUT} outputs, 2,745 and 752 pass gates to rebind, yielding 2,141 and 439 executables, 2,032 and 420 positive-score tasks, and 1,898 and 367 full passes (134 and 53 partial; 109 and 19 zero-score; e.g., \textsc{Qwen3-30B-A3B-Think} has 1 zero-gain \StratumTwo{} rebind). Across SFT/RL/OPD/RL-OPD non-full-pass \StratumTwo{} executables (43/48/54/49), first mismatches fall at scan~0 on 34/33/40/36 (143), scans 1--7 on 9/14/13/13 (49), scan $\ge 8$ on 0/0/1/0 (1), and runtime bounds exit without prior output mismatch on 0/1/0/0 (1), confirming early-scan defects.

\end{document}